\documentclass[11pt,a4paper]{article}

\usepackage[margin=1in]{geometry}
\usepackage{amsmath,amssymb,amsfonts,bm,mathtools}
\usepackage{graphicx}
\usepackage{booktabs,multirow,tabularx,array}
\usepackage{siunitx}
\usepackage{caption,subcaption}
\usepackage{float}
\usepackage{microtype}
\usepackage{hyperref}
\usepackage{xcolor}
\usepackage{enumitem}
\usepackage{placeins}
\usepackage{authblk}

\hypersetup{colorlinks=true,linkcolor=blue,citecolor=blue,urlcolor=blue,pdftitle={Reheating constraints for large-field Coleman--Weinberg inflation in unimodular gravity: an Einstein-frame analysis},pdfauthor={Amirhossein Firouzi and Hossein Ghaffarnejad}}
\graphicspath{{figures/}}
\newcommand{\MP}{M_{\rm P}}

\newcommand{\eff}{\rm eff}
\newcommand{\CW}{\rm CW}
\newcommand{\E}{\rm E}

\newcommand{\As}{A_{\rm s}}

\newcommand{\lambdabar}{\widetilde{\lambda}_0}
\newcommand{\dd}{\,\mathrm{d}}

\title{Reheating constraints for large-field Coleman--Weinberg inflation in unimodular gravity}
\author{Amirhossein Firouzi\thanks{E-mail: \href{mailto:amirhosseinfirouzi@semnan.ac.ir}{amirhosseinfirouzi@semnan.ac.ir}}}
\author{Hossein Ghaffarnejad\thanks{E-mail: \href{mailto:hghafarnejad@semnan.ac.ir}{hghafarnejad@semnan.ac.ir}}}
\affil{Faculty of Physics, Semnan University, Semnan, Iran, P.O. Box: 35131--37004}
\date{}

\begin{document}
\maketitle

\begin{abstract}
We derive the reheating constraints for the large-field branch of Coleman--Weinberg (CW) inflation in unimodular scalar--tensor gravity, using the Einstein-frame formulation of the model. The scalar dynamics are described by the Einstein-frame potential and the field-space kinetic factor generated by the Weyl transformation. We apply the constant-effective-equation-of-state matching method for single-field inflation and determine the reheating e-fold number, $N_{\rm re}$, and temperature, $T_{\rm re}$, as functions of the scalar spectral index and the effective reheating equation-of-state parameter. The numerical analysis uses the amplitude-normalized large-field solutions for $N_*=50,60,70$, retaining the unimodular integration constant. For the four benchmark values $w_{\rm re}=-1,-1/3,0,1/6$, positive formal reheating durations occur for $N_*=50$, whereas the selected $N_*=60$ solutions give no nonnegative duration and the $N_*=70$ trajectory has no overlap with the adopted 68\% scalar-index interval. We also consider the stiff-fluid values $w_{\rm re}=2/3,1$, for which formal matching solutions occur at $N_*=60$ and, at 95\% scalar-index confidence, at $N_*=70$. The radiation-like case $w_{\rm re}=1/3$ is governed by a separate matching condition, which is not satisfied by the selected parameter sets. We further show that the positive-integration-constant branch develops a negative minimum of the Einstein-frame potential along the post-inflationary descent interval. The resulting $N_{\rm re}$ and $T_{\rm re}$ values are therefore the constraints implied by the constant-$w_{\rm re}$ matching prescription; interpreting them as a complete transition to a radiation-dominated universe requires the residual vacuum-energy contribution to be resolved.
\end{abstract}


\section{Introduction}

Inflation provides a mechanism for generating the primordial perturbations that seed the large-scale structure of the Universe and offers a dynamical account of the initial conditions of the hot Big-Bang cosmology. Although the inflationary stage is constrained by measurements of the cosmic microwave background (CMB), the transition from inflation to the subsequent radiation-dominated era remains much less directly constrained. During this transition, the energy stored in the inflaton sector is transferred to relativistic degrees of freedom. The duration of this stage, its effective equation of state, and the temperature at which radiation domination begins are conventionally described by the reheating e-fold number $N_{\rm re}$, the effective equation-of-state parameter $w_{\rm re}$, and the reheating temperature $T_{\rm re}$, respectively. These quantities connect the inflationary predictions to the later thermal history of the Universe [2--5].

A widely used approach is to approximate the reheating epoch by a constant effective equation of state. Combining the redshift of the energy density during reheating with entropy conservation after reheating relates $N_{\rm re}$ and $T_{\rm re}$ to the inflationary quantities at horizon exit and at the end of inflation [2]. The resulting constraints are phenomenological: they do not determine the microscopic decay channels of the inflaton, but they allow one to test whether a given inflationary trajectory can be consistently matched to a standard radiation-dominated cosmology. This approach has been applied to a variety of single-field inflationary models and to Higgs inflation in unimodular gravity [3--6]. In particular, Malekpour and Nozari studied reheating in unimodular Higgs inflation and presented the dependence of $N_{\rm re}$ and $T_{\rm re}$ on the scalar spectral index, the variation of $N_{\rm re}$ with $w_{\rm re}$, and representative reheating constraints [3].

We carry out the corresponding analysis for the Coleman--Weinberg model in unimodular scalar--tensor gravity, using the Einstein-frame formulation of our recent study [1]. The calculation is restricted to the large-field branch, where the positive unimodular integration constant shifts the scalar predictions toward the combined CMB posterior region. We start from the Einstein-frame potential and field-space metric of the CW model and use the canonical single-field reheating matching relations. The distinction is important because the Weyl transformation changes both the scalar kinetic factor and the effective potential, while the reheating matching formula must be expressed in terms of the inflationary quantities computed in the same frame.

Our analysis has two parts. First, we determine the formal reheating constraints that follow from the standard constant-$w_{\rm re}$ matching prescription, using the amplitude-normalized large-field numerical solutions of Ref.~[1]. We reproduce the four representative values $w_{\rm re}=-1,-1/3,0,1/6$ used in Ref.~[3], and also display the stiff cases $w_{\rm re}=2/3,1$ to show how the sign of the matching relation changes across $w_{\rm re}=1/3$. Second, we examine the post-inflationary Einstein-frame potential along the field interval traversed after inflation. This check is essential because the standard matching equations assume that the energy density of the dominant component redshifts as a power law during reheating. A residual negative vacuum contribution does not obey that scaling and can invalidate the interpretation of the formal matching temperature as the onset of a conventional radiation era.

The paper is organized as follows. In Sec.~2 we summarize the Einstein-frame CW model and its large-field inflationary solutions. Section~3 derives the reheating matching equations in the Einstein frame. Section~4 describes the numerical inputs and observational selections. The formal reheating constraints are presented in Sec.~5, while Sec.~6 examines the post-inflationary potential and its vacuum-energy problem. We discuss the scope of the calculation and conclude in Sec.~7. Some useful derivatives are collected in Appendix~A.

\section{Large-field CW inflation in the Einstein frame}

\subsection{Einstein-frame action and canonical scalar}

We take as our starting point the Einstein-frame formulation of the unimodular CW model derived in Ref.~[1]. In reduced Planck units, $\MP=1$, the conformal factor is
\begin{equation}
 F(\phi)=1+\xi\left(\phi^2-\phi_0^2\right),
 \label{eq:F}
\end{equation}
where $\xi$ is the nonminimal-coupling parameter and $\phi_0$ is the radiative symmetry-breaking scale. The shift in Eq.~(\ref{eq:F}) normalizes the conformal factor to unity at the CW reference minimum, $F(\phi_0)=1$. The Einstein-frame scalar sector can be written in the standard single-field form
\begin{equation}
 S_{\E}=\int\dd^4x\sqrt{-g_{\E}}\left[\frac{1}{2}R_{\E}
 -\frac{1}{2}K(\phi)g_{\E}^{\mu\nu}\partial_\mu\phi\partial_\nu\phi
 -U_{\eff}(\phi)\right],
 \label{eq:SE}
\end{equation}
where the unimodular constraint and the Bianchi identity imply that the Lagrange multiplier is a spacetime constant. We denote the corresponding Einstein-frame integration constant by $\lambdabar$. The potential is
\begin{equation}
 U_{\eff}(\phi)=\frac{V_{\CW}(\phi)-\lambdabar}{F(\phi)^2}.
 \label{eq:U}
\end{equation}
The CW potential is taken to be
\begin{equation}
 V_{\CW}(\phi)=\gamma\left[\phi^4\left(\ln\frac{\phi}{\phi_0}-\frac14\right)
 +\frac{\phi_0^4}{4}\right],
 \label{eq:VCW}
\end{equation}
where $\gamma$ is the dimensionless self-coupling. In the numerical analysis we use the parameter convention of Ref.~[1], with $\phi_0=1$ and all dimensionful quantities measured in reduced Planck units unless explicitly restored.

The noncanonical kinetic factor generated by the Weyl transformation is
\begin{equation}
 K(\phi)=\frac{1}{F(\phi)}+
 \frac{3}{2}\left(\frac{F_{,\phi}}{F(\phi)}\right)^2
 =\frac{1+\xi(\phi^2-\phi_0^2)+6\xi^2\phi^2}{F(\phi)^2}.
 \label{eq:K}
\end{equation}
A canonically normalized scalar $\chi$ is therefore defined through
\begin{equation}
 \frac{\dd\chi}{\dd\phi}=\sqrt{K(\phi)}.
 \label{eq:canonical}
\end{equation}
All derivatives of the potential with respect to the canonical field must include this field-space factor. We keep $\phi$ as the numerical integration variable, but evaluate the slow-roll parameters using Eq.~(\ref{eq:canonical}).

\subsection{Slow-roll parameters and inflationary normalization}

For a single canonical scalar with potential $U_{\eff}(\chi)$, the potential slow-roll parameters are
\begin{equation}
 \epsilon_V=\frac{1}{2}\left(\frac{U_{,\chi}}{U}\right)^2,
 \qquad
 \eta_V=\frac{U_{,\chi\chi}}{U}.
 \label{eq:sr-canonical}
\end{equation}
In terms of $\phi$, these become
\begin{align}
 \epsilon_V(\phi)&=\frac{1}{2K(\phi)}
 \left(\frac{U_{,\phi}}{U}\right)^2,\label{eq:epsilon}\\
 \eta_V(\phi)&=\frac{1}{K(\phi)U}
 \left[U_{,\phi\phi}-\frac{K_{,\phi}}{2K}U_{,\phi}\right].
 \label{eq:eta}
\end{align}
The slow-roll e-fold number between horizon exit and the end of inflation is
\begin{equation}
 N_*\simeq\int_{\phi_{\rm end}}^{\phi_*}
 K(\phi)\frac{U_{\eff}(\phi)}{U_{\eff,\phi}(\phi)}\dd\phi,
 \label{eq:Nstar}
\end{equation}
where the large-field trajectory satisfies $\phi_*>\phi_{\rm end}>\phi_0$. The endpoint used in the parent inflationary scan is defined by $\epsilon_V(\phi_{\rm end})=1$. The scalar amplitude and the leading-order inflationary observables are
\begin{equation}
 \As=\frac{U_*}{24\pi^2\MP^4\epsilon_{V*}},\qquad
 n_s=1-6\epsilon_{V*}+2\eta_{V*},\qquad r=16\epsilon_{V*}.
 \label{eq:inflobs}
\end{equation}
The CW coupling $\gamma$ is re-normalized at every value of $\lambdabar$ so that $\As=2.1\times10^{-9}$ is maintained, as in Ref.~[1]. This point is important: the reheating analysis does not hold $\gamma$ fixed while varying the unimodular integration constant.

For reference, the preferred values of $\xi$ and the zero-integration-constant predictions obtained in Ref.~[1] are reproduced in Table~\ref{tab:baseline}. These are the baseline points about which the positive-$\lambdabar$ large-field solutions are generated; the reheating constraints below use the full amplitude-normalized $\lambdabar$ grid rather than only the baseline values.
\begin{table}[H]
\centering
\caption{Baseline large-field inflationary predictions at $\lambdabar=0$ from Ref.~[1].}
\label{tab:baseline}
\begin{tabular}{ccccccc}
\toprule
$N_*$ & $\xi_{\rm best}$ & $n_s$ & $r$ & $\gamma$ & $\phi_*$ & $\phi_{\rm end}$ \\
\midrule
50 & 0.05478 & 0.970845 & 0.053562 & $1.6613\times10^{-12}$ & 29.3586 & 3.0296\\
60 & 0.04609 & 0.975883 & 0.043659 & $9.2476\times10^{-13}$ & 32.7735 & 3.0903\\
70 & 0.03981 & 0.979449 & 0.036746 & $5.6440\times10^{-13}$ & 35.8710 & 3.1371\\
\bottomrule
\end{tabular}
\end{table}

The positive integration constant is the branch relevant to the combined-data overlap identified in Ref.~[1]. The scalar-index intervals adopted in that analysis are
\begin{equation}
 n_s=0.97405^{+0.00315}_{-0.00315}\quad(68\%),\qquad
 n_s=0.97405^{+0.00645}_{-0.00645}\quad(95\%),
 \label{eq:nsintervals}
\end{equation}
which we use as one-dimensional selection windows. The corresponding integration-constant ranges for the large-field branch are summarized in Table~\ref{tab:lambdaranges}. These marginal intervals are useful for displaying the dependence on $n_s$, but a one-dimensional $n_s$ cut is not equivalent to a full selection from the joint $(n_s,r)$ posterior. We return to this qualification in Sec.~4.
\begin{table}[H]
\centering
\caption{Positive-$\lambdabar$ intervals used to select the large-field solutions. The entries are the one-dimensional marginal ranges quoted in Ref.~[1].}
\label{tab:lambdaranges}
\begin{tabular}{cccc}
\toprule
$N_*$ & 68\% interval & 95\% interval & Status at 68\%\\
\midrule
50 & $[3.39\times10^{-12},\,4.69\times10^{-9}]$ & $[0,\,2.49\times10^{-8}]$ & overlap\\
60 & $[0,\,2.00\times10^{-10}]$ & $[0,\,2.69\times10^{-9}]$ & overlap\\
70 & -- & $[0,\,1.38\times10^{-10}]$ & no overlap\\
\bottomrule
\end{tabular}
\end{table}

\section{Reheating matching in the Einstein frame}

\subsection{Constant equation of state}

We follow the standard single-field matching procedure of Ref.~[2]. The number of e-folds during reheating is defined by
\begin{equation}
 N_{\rm re}=\ln\left(\frac{a_{\rm re}}{a_{\rm end}}\right),
 \label{eq:Nredef}
\end{equation}
where $a_{\rm end}$ and $a_{\rm re}$ are the Einstein-frame scale factors at the end of inflation and at the onset of radiation domination. If the total energy density is dominated by a component with a constant effective equation of state $w_{\rm re}$, energy conservation gives
\begin{equation}
 \rho(a)\propto a^{-3(1+w_{\rm re})},\qquad
 \frac{\rho_{\rm end}}{\rho_{\rm re}}
 =\exp\left[3(1+w_{\rm re})N_{\rm re}\right].
 \label{eq:rhoscaling}
\end{equation}
At the beginning of radiation domination,
\begin{equation}
 \rho_{\rm re}=\frac{\pi^2}{30}g_{\rm re}T_{\rm re}^4,
 \label{eq:rhore}
\end{equation}
where $g_{\rm re}\equiv g_{\rho,\rm re}$ denotes the effective number of relativistic degrees of freedom in the energy density. In the high-temperature Standard Model limit, the energy- and entropy-density counts are equal and take the value $g_{\rho,\rm re}=g_{s,\rm re}=106.75$ \cite{Husdal2016,KolbTurner1990}. Following the standard end-of-inflation matching approximation, we use
\begin{equation}
 \rho_{\rm end}\simeq\frac{3}{2}U_{\rm end}.
 \label{eq:rhoend}
\end{equation}
This relation follows when the end of inflation is characterized by $w_{\rm end}\simeq-1/3$. In our numerical implementation, $\phi_{\rm end}$ is taken from the potential slow-roll endpoint $\epsilon_V=1$ used in Ref.~[1], so Eq.~(\ref{eq:rhoend}) is a standard matching approximation rather than the result of an exact background integration through the end of inflation.

After reheating, we assume adiabatic evolution of the thermal bath. Entropy conservation gives
\begin{equation}
 g_{s,\rm re}T_{\rm re}^3a_{\rm re}^3
 =g_{s,0}T_0^3a_0^3,
 \label{eq:entropy}
\end{equation}
where the present entropy count is $g_{s,0}=43/11$. This follows from the instantaneous-neutrino-decoupling approximation: $T_{\nu,0}/T_0=(4/11)^{1/3}$ after electron--positron annihilation, giving $g_{s,0}=2+(7/8)\,6(4/11)=43/11$ \cite{Husdal2016,KolbTurner1990}. At reheating we set $g_{s,\rm re}=g_{\rm re}=106.75$, as appropriate to the high-temperature Standard Model limit. Using the horizon-crossing relation $k_*=a_*H_*$ and
\begin{equation}
 \frac{a_{\rm end}}{a_*}=e^{N_*},\qquad
 \frac{a_{\rm re}}{a_{\rm end}}=e^{N_{\rm re}},
 \label{eq:scalechain}
\end{equation}
one obtains the usual matching relation between the pivot scale and the present thermal bath. Combining Eqs.~(\ref{eq:rhoscaling})--(\ref{eq:scalechain}), and using Eq.~(\ref{eq:rhoend}), yields for $w_{\rm re}\neq1/3$
\begin{equation}
 N_{\rm re}=\frac{4}{1-3w_{\rm re}}
 \left[
 C_U-N_*-\ln\left(\frac{U_{\rm end}^{1/4}}{H_*}\right)
 \right],
 \label{eq:NreCook}
\end{equation}
where
\begin{equation}
 C_U=-\frac14\ln\left(\frac{45}{\pi^2g_{\rm re}}\right)
 -\frac13\ln\left(\frac{11g_{\rm re}}{43}\right)
 -\ln\left(\frac{k_*}{a_0T_0}\right).
 \label{eq:CU}
\end{equation}
We adopt the pivot scale $k_*=0.05\,\mathrm{Mpc}^{-1}$ used in the Planck 2018 cosmological-parameter analysis \cite{Planck2018VI} and the present CMB temperature $T_0=2.7255\,\mathrm{K}$, corresponding to the FIRAS determination $T_0=2.72548\pm0.00057\,\mathrm{K}$ \cite{Fixsen2009}. Setting $a_0=1$ and converting $k_*$ and $T_0$ to natural units, with $g_{\rm re}=106.75$, Eq.~(\ref{eq:CU}) gives
\begin{equation}
 C_U=61.5472.
 \label{eq:CUnumerical}
\end{equation}
We keep $g_{\rm re}=g_{s,\rm re}=106.75$ fixed throughout the scan. Rows with inferred temperatures below the range in which the full Standard Model particle content is relativistic are therefore evaluated within this constant-$g$ approximation.

The logarithm in Eq.~(\ref{eq:NreCook}) is explicitly written in terms of $U_{\rm end}$. Equivalently, if it is written in terms of $\rho_{\rm end}=3U_{\rm end}/2$, the constant must be shifted to
\begin{equation}
 C_\rho=C_U+\frac14\ln\left(\frac32\right)=61.6486.
 \label{eq:Crho}
\end{equation}
This distinction avoids counting the factor $3/2$ twice.

The Hubble scale at horizon exit is determined from the scalar amplitude and tensor-to-scalar ratio,
\begin{equation}
 H_*^2=\frac{\pi^2}{2}\As r\,\MP^2.
 \label{eq:Hstar}
\end{equation}
Once $N_{\rm re}$ is known, the reheating temperature follows from Eqs.~(\ref{eq:rhore}) and (\ref{eq:rhoscaling}):
\begin{equation}
 T_{\rm re}=\left(\frac{30\rho_{\rm end}}{\pi^2g_{\rm re}}\right)^{1/4}
 \exp\left[-\frac34(1+w_{\rm re})N_{\rm re}\right]
 =\left(\frac{45U_{\rm end}}{\pi^2g_{\rm re}}\right)^{1/4}
 \exp\left[-\frac34(1+w_{\rm re})N_{\rm re}\right].
 \label{eq:Tre}
\end{equation}
All temperatures quoted below are in GeV after restoring the reduced Planck mass, $\MP=2.435\times10^{18}\,\mathrm{GeV}$.

\subsection{The radiation-like case}

The case $w_{\rm re}=1/3$ must not be evaluated by substituting $w_{\rm re}=1/3$ into Eq.~(\ref{eq:NreCook}), because the coefficient of $N_{\rm re}$ vanishes in the matching relation. Instead, the model must satisfy the consistency condition
\begin{equation}
 B\equiv C_U-N_*-\ln\left(\frac{U_{\rm end}^{1/4}}{H_*}\right)=0.
 \label{eq:Brad}
\end{equation}
If this equality holds, the matching equations do not determine $N_{\rm re}$; if it does not hold, a purely radiation-like reheating stage is incompatible with that inflationary point under the adopted matching prescription. We evaluate this condition separately for each selected sample.

\subsection{Equation-of-state choices}

For direct comparison with Ref.~[3], our principal representative values are
\begin{equation}
 w_{\rm re}=-1,\quad -\frac13,\quad 0,\quad \frac16.
 \label{eq:wmain}
\end{equation}
The $w_{\rm re}=-1$ entry is retained to reproduce the phenomenological comparison made in that work; mathematically it is understood as the limiting value $w_{\rm re}\to-1^+$ of the constant-$w$ matching expression and is not proposed as a microscopic oscillatory reheating phase. We also show $w_{\rm re}=2/3$ and $1$ as stiff-fluid extensions within the broad phenomenological range discussed in the single-field reheating literature [2]. These additional cases are useful because the denominator in Eq.~(\ref{eq:NreCook}) changes sign at $w_{\rm re}=1/3$.

\section{Numerical method and observational selection}

The numerical calculation uses the large-field amplitude-normalized grid supplied with the updated inflationary analysis. For every grid point $(N_*,\xi,\lambdabar,\gamma)$, the slow-roll equations are solved with the corresponding value of $\gamma$ already adjusted to reproduce $\As=2.1\times10^{-9}$. We then determine $\phi_{\rm end}$ from $\epsilon_V=1$, solve Eq.~(\ref{eq:Nstar}) for $\phi_*$, and calculate $n_s$, $r$, $U_*$, $U_{\rm end}$ and $H_*$. The reheating quantities are obtained from Eqs.~(\ref{eq:NreCook}) and (\ref{eq:Tre}).

The input grid contains 467 records across the scanned large-field parameter ranges. We retain the nonnegative integration-constant branch relevant to the observationally overlapping large-field solutions; this leaves 397 numerical solutions, including three $\lambdabar=0$ baseline points. The 68\% and 95\% selections are then made using the marginal $n_s$ intervals and the corresponding $\lambdabar$ windows in Table~\ref{tab:lambdaranges}. For $N_*=70$, there is no 68\% scalar-index overlap, so the 95\% selection is used when a 70-e-fold result is displayed.

This selection procedure follows the one-dimensional marginal cuts reported in Ref.~[1]. It is not a new Monte Carlo analysis of the joint posterior in the $(n_s,r)$ plane. In particular, the tensor-to-scalar ratio must also be checked against the joint observational contours for any final claim of observational viability. The numerical results in this paper should therefore be read as reheating constraints conditional on the selected inflationary trajectories, not as a replacement for the full posterior analysis of Ref.~[1].

We compare the inferred reheating temperature with the conservative lower bound from Big Bang nucleosynthesis (BBN),
\begin{equation}
 T_{\rm re}\geq 4\,\mathrm{MeV},
 \label{eq:BBN}
\end{equation}
which is adopted in the BBN analyses of Refs.~[8,9]. In this paper, $T_{\rm re}$ is defined by the standard entropy-matching prescription; it is not obtained from a microscopic inflaton-decay or thermalization calculation.

The reheating quantities in this work are defined in the Einstein frame, consistently with the inflationary potential and Hubble scale used in the matching equations. The inflationary action of Ref.~[1] does not specify the matter-sector action. Consequently, $T_{\rm re}$ denotes the Einstein-frame temperature defined by the entropy-matching relation. If matter is minimally coupled in the Jordan frame, the Weyl transformation makes its Einstein-frame masses and thermal variables conformal-factor dependent; the temperature measured by that matter sector is then obtained only after its coupling to the scalar--tensor sector has been specified. No Jordan-frame matter temperature is identified with $T_{\rm re}$ in the present calculation.

\section{Formal reheating constraints}

\subsection{Reheating e-folds and temperature versus the scalar index}

\begin{figure}[H]
 \centering
 \includegraphics[width=0.82\textwidth]{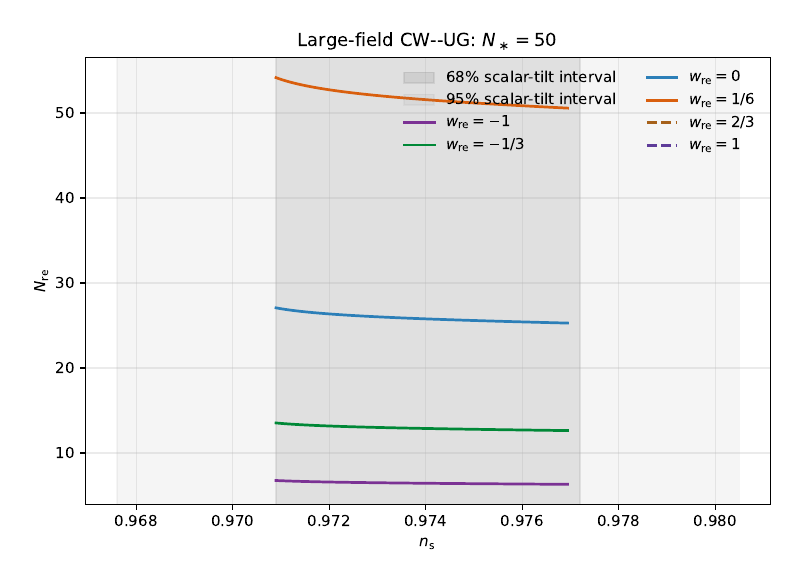}
 \caption{Formal reheating e-fold number as a function of $n_s$ for $N_*=50$. The four solid curves correspond to $w_{\rm re}=-1,-1/3,0,1/6$; the dashed curves show the stiff extensions $w_{\rm re}=2/3,1$. Shaded vertical bands indicate the 68\% and 95\% marginal scalar-index intervals. Only nonnegative values of $N_{\rm re}$ are shown.}
 \label{fig:Nre50}
\end{figure}

\begin{figure}[H]
 \centering
 \includegraphics[width=0.82\textwidth]{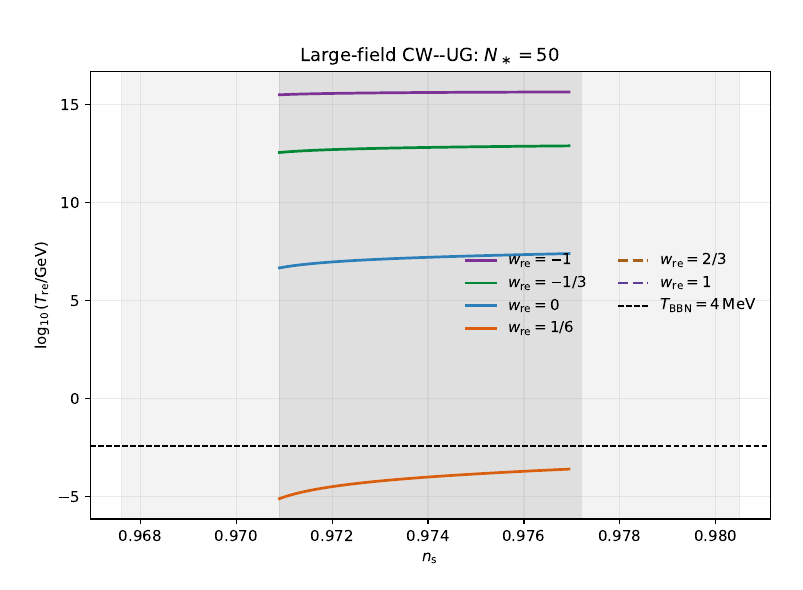}
 \caption{The corresponding formal reheating temperature, $\log_{10}(T_{\rm re}/{\rm GeV})$, versus $n_s$ for $N_*=50$. The horizontal dashed line marks the conservative BBN benchmark $T_{\rm re}=4\,\mathrm{MeV}$.}
 \label{fig:Tre50}
\end{figure}

\begin{figure}[H]
 \centering
 \includegraphics[width=0.82\textwidth]{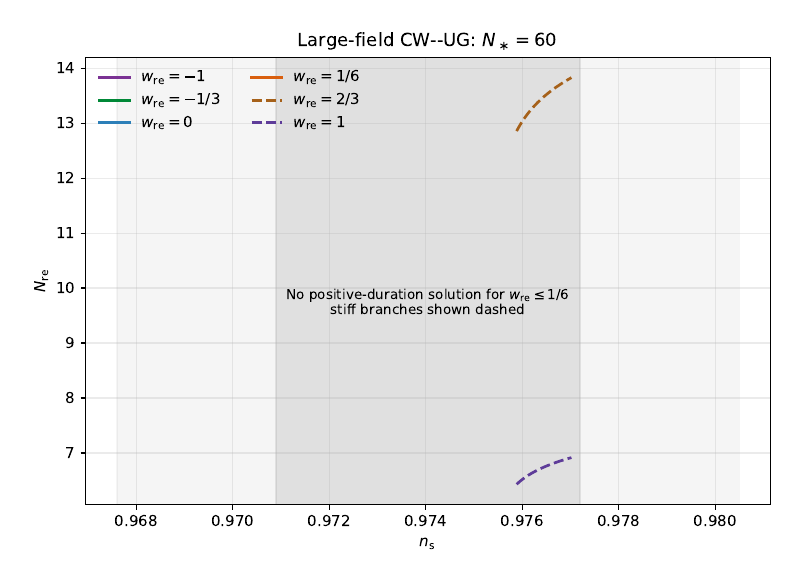}
 \caption{Formal reheating e-fold number versus $n_s$ for $N_*=60$. No nonnegative-duration solution is obtained for the four representative values $w_{\rm re}\leq1/6$; the dashed curves show the stiff cases $w_{\rm re}=2/3,1$.}
 \label{fig:Nre60}
\end{figure}

\begin{figure}[H]
 \centering
 \includegraphics[width=0.82\textwidth]{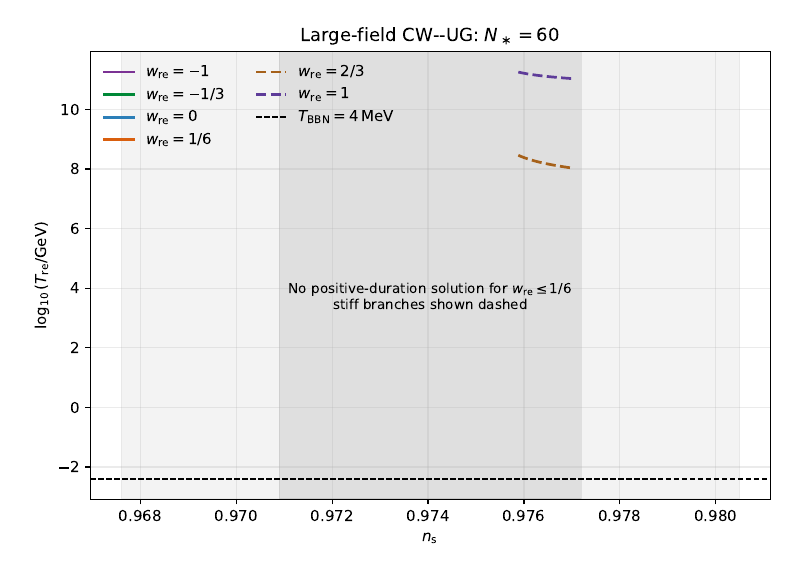}
 \caption{Formal reheating temperature versus $n_s$ for $N_*=60$. Only the stiff solutions have nonnegative reheating duration in the displayed parameter interval.}
 \label{fig:Tre60}
\end{figure}

\begin{figure}[H]
 \centering
 \includegraphics[width=0.82\textwidth]{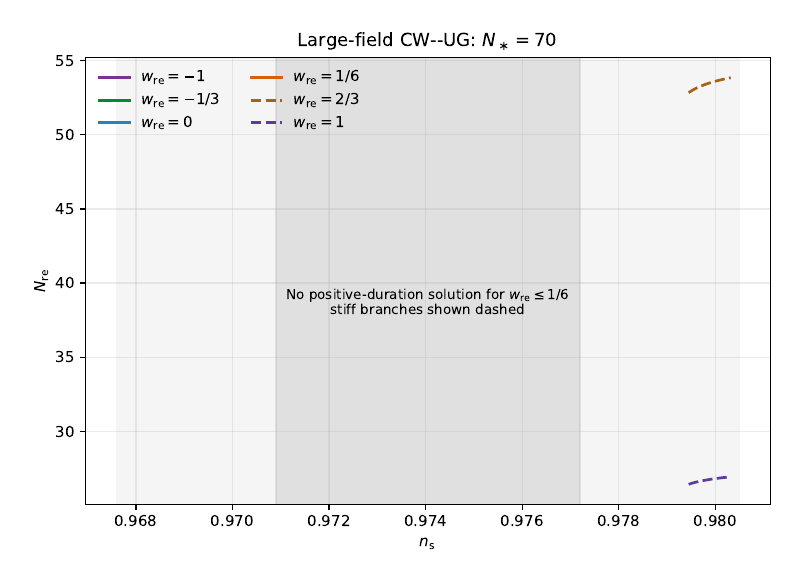}
 \caption{Formal reheating e-fold number versus $n_s$ for $N_*=70$. There is no 68\% scalar-index overlap for this trajectory; the displayed solutions use the 95\% interval. Nonnegative durations occur only for the stiff cases $w_{\rm re}=2/3,1$.}
 \label{fig:Nre70}
\end{figure}

\begin{figure}[H]
 \centering
 \includegraphics[width=0.82\textwidth]{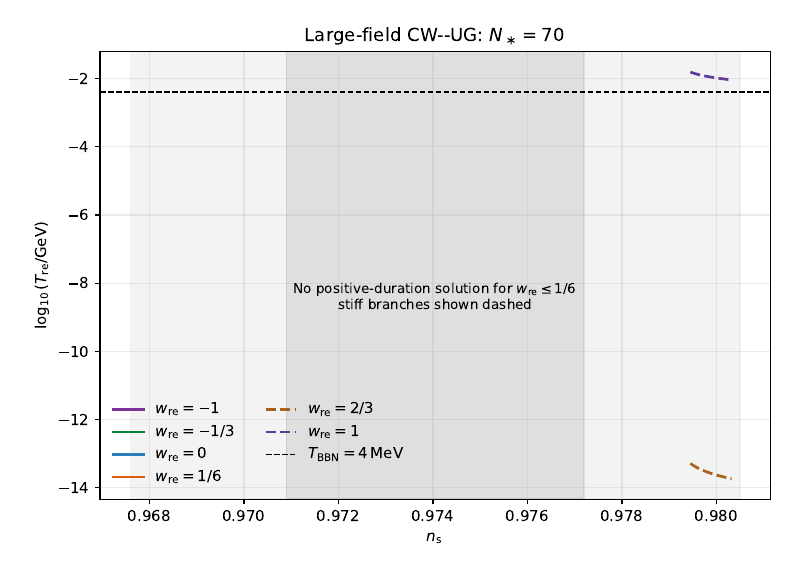}
 \caption{Formal reheating temperature versus $n_s$ for $N_*=70$ in the 95\% scalar-index interval. The $w_{\rm re}=1$ branch lies above the conservative BBN benchmark, whereas the $w_{\rm re}=2/3$ branch does not.}
 \label{fig:Tre70}
\end{figure}

Figures~\ref{fig:Nre50}--\ref{fig:Tre70} show the formal dependence of $N_{\rm re}$ and $\log_{10}T_{\rm re}$ on $n_s$ for the representative equation-of-state values in Eq.~(\ref{eq:wmain}) and for the additional stiff cases. The curves are restricted to the scalar-index-selected parameter intervals. The shaded regions indicate the 68\% and 95\% marginal intervals for $n_s$ quoted in Ref.~[1]. Dashed curves denote the stiff cases $w_{\rm re}=2/3,1$.

For $N_*=50$, the matching bracket $B$ defined in Eq.~(\ref{eq:Brad}) is positive over the 68\% interval. Thus, for the four values $w_{\rm re}\leq1/6$, Eq.~(\ref{eq:NreCook}) gives a positive reheating duration. The corresponding values are summarized in Table~\ref{tab:main68}. The $w_{\rm re}=0$ case gives
\begin{equation}
 N_{\rm re}\simeq25.3\text{--}27.1,\qquad
 T_{\rm re}\simeq4.7\times10^6\text{--}2.5\times10^7\,\mathrm{GeV},
 \label{eq:N50w0}
\end{equation}
which passes the nominal BBN temperature bound. By contrast, the $w_{\rm re}=1/6$ case gives a very long formal reheating duration and a temperature below the BBN benchmark. The $w_{\rm re}=-1$ and $-1/3$ cases yield higher formal temperatures, although the former is included only as a limiting phenomenological comparison.

For $N_*=60$, the matching bracket is negative throughout the 68\% and 95\% scalar-index selections. Consequently, the four representative cases in Eq.~(\ref{eq:wmain}), all of which satisfy $w_{\rm re}<1/3$, lead to negative values of $N_{\rm re}$ and are not acceptable as reheating durations. Positive formal durations are recovered only on the stiff side of the matching relation, for $w_{\rm re}=2/3$ or $1$. For $N_*=70$, the scalar-index interval has no 68\% overlap; at 95\% confidence the matching bracket is also negative, so again only the stiff cases give nonnegative formal durations. These sign changes are a direct consequence of Eq.~(\ref{eq:NreCook}): the sign of $N_{\rm re}$ depends on both the sign of $B$ and the sign of $1-3w_{\rm re}$.

\begin{table}[H]
\centering
\caption{Formal reheating constraints for the 68\% scalar-index selection and the four representative equation-of-state values used in Ref.~[3]. The quoted ranges are extrema over the selected numerical solutions. ``No'' means that the matching expression gives no nonnegative $N_{\rm re}$ for the selected points.}
\label{tab:main68}
\small
\resizebox{\textwidth}{!}{%
\begin{tabular}{cccccc}
\toprule
$N_*$ & $w_{\rm re}$ & $N_{\rm re}$ & $T_{\rm re}$ [GeV] & BBN test & Selected points\\
\midrule
50 & $-1$ & $6.32$--$6.77$ & $(3.09$--$4.31)\times10^{15}$ & pass & 40\\
50 & $-1/3$ & $12.65$--$13.54$ & $(3.55$--$7.73)\times10^{12}$ & pass & 40\\
50 & $0$ & $25.29$--$27.08$ & $(4.66$--$24.9)\times10^{6}$ & pass & 40\\
50 & $1/6$ & $50.58$--$54.17$ & $(8.06\times10^{-6}$--$2.59\times10^{-4})$ & fail & 40\\
60 & $-1,-1/3,0,1/6$ & no nonnegative duration & -- & -- & 42\\
70 & $-1,-1/3,0,1/6$ & no 68\% scalar-index overlap & -- & -- & 0\\
\bottomrule
\end{tabular}%
}
\end{table}

For completeness, Table~\ref{tab:main95} reports the corresponding 95\% scalar-index selection. Its qualitative pattern is unchanged: the four comparison values give nonnegative durations for $N_*=50$, but not for $N_*=60$ or $N_*=70$. The wider 95\% interval changes the numerical endpoints and enlarges the range of $T_{\rm re}$, but does not reverse the sign of the matching bracket in the latter two cases.

\begin{table}[H]
\centering
\caption{Formal reheating constraints for the 95\% scalar-index selection and the four representative equation-of-state values.}
\label{tab:main95}
\small
\resizebox{\textwidth}{!}{%
\begin{tabular}{cccccc}
\toprule
$N_*$ & $w_{\rm re}$ & $N_{\rm re}$ & $T_{\rm re}$ [GeV] & BBN test & Selected points\\
\midrule
50 & $-1$ & $6.21$--$6.79$ & $(3.05$--$4.38)\times10^{15}$ & pass & 69\\
50 & $-1/3$ & $12.42$--$13.57$ & $(3.44$--$8.82)\times10^{12}$ & pass & 69\\
50 & $0$ & $24.83$--$27.14$ & $(4.39$--$35.8)\times10^{6}$ & pass & 69\\
50 & $1/6$ & $49.66$--$54.29$ & $(7.14\times10^{-6}$--$5.87\times10^{-4})$ & fail & 69\\
60 & $-1,-1/3,0,1/6$ & no nonnegative duration & -- & -- & 57\\
70 & $-1,-1/3,0,1/6$ & no nonnegative duration & -- & -- & 40\\
\bottomrule
\end{tabular}%
}
\end{table}

The stiff cases are displayed separately in Table~\ref{tab:stiff}. They demonstrate that the $N_*=60$ and $N_*=70$ trajectories can be matched with positive $N_{\rm re}$ if the effective reheating fluid is stiffer than radiation. For $N_*=70$, the 95\% result with $w_{\rm re}=1$ gives $T_{\rm re}\simeq9$--$15\,\mathrm{MeV}$, which lies above the conservative 4 MeV benchmark. The $w_{\rm re}=2/3$ solution for the same $N_*$ is far below the BBN bound. These stiff cases are an extension of the four-value comparison in Ref.~[3], not a claim that the CW model necessarily realizes such an equation of state.

\begin{table}[H]
\centering
\caption{Formal solutions in the stiff-equation-of-state extension. The $N_*=60$ entries use both 68\% and 95\% scalar-index selections; the $N_*=70$ entries exist only at 95\%.}
\label{tab:stiff}
\small
\begin{tabular}{ccccc}
\toprule
$N_*$ & confidence & $w_{\rm re}$ & $N_{\rm re}$ & $T_{\rm re}$ [GeV]\\
\midrule
60 & 68\% & $2/3$ & $12.86$--$13.83$ & $(1.07$--$2.89)\times10^8$\\
60 & 68\% & $1$ & $6.43$--$6.91$ & $(1.07$--$1.79)\times10^{11}$\\
60 & 95\% & $2/3$ & $12.86$--$14.75$ & $(3.95\times10^7$--$2.89\times10^8)$\\
60 & 95\% & $1$ & $6.43$--$7.37$ & $(6.29\times10^{10}$--$1.79\times10^{11}$)\\
70 & 95\% & $2/3$ & $52.85$--$53.86$ & $(1.83$--$5.16)\times10^{-14}$\\
70 & 95\% & $1$ & $26.42$--$26.93$ & $(9.10$--$15.4)\times10^{-3}$\\
\bottomrule
\end{tabular}
\end{table}


\subsection{Dependence on the effective equation of state}

\begin{figure}[H]
 \centering
 \includegraphics[width=\textwidth]{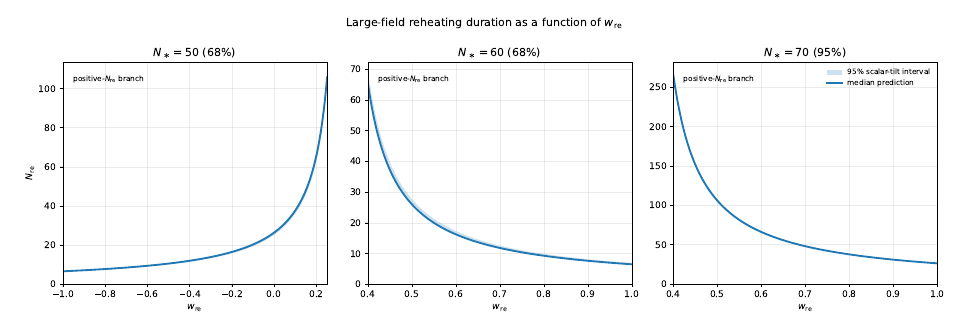}
 \caption{Positive-$N_{\rm re}$ branches as functions of $w_{\rm re}$ for $N_*=50$ (68\% scalar-index interval), $N_*=60$ (68\%), and $N_*=70$ (95\%). The shaded band displays the variation across the selected scalar-index interval. The pole at $w_{\rm re}=1/3$ separates the low- and high-$w_{\rm re}$ branches.}
 \label{fig:Nrew}
\end{figure}

Figure~\ref{fig:Nrew} displays the allowed positive-duration branch of $N_{\rm re}$ as a function of $w_{\rm re}$. Since
\begin{equation}
 N_{\rm re}=\frac{4B}{1-3w_{\rm re}},
 \label{eq:linearw}
\end{equation}
the curve has a pole at $w_{\rm re}=1/3$, and the physical sign of the duration changes when this value is crossed. For $N_*=50$, $B>0$ in the selected interval, and positive durations occur on the $w_{\rm re}<1/3$ side. For $N_*=60$ and $N_*=70$, $B<0$, and the positive-duration branch lies on the $w_{\rm re}>1/3$ side. The figure therefore makes explicit why the four values used in Ref.~[3] do not give nonnegative durations for the $N_*=60$ and 70 trajectories in the present model.

\subsection{Radiation-like reheating}

The radiation-like case is governed by the residual $B$ in Eq.~(\ref{eq:Brad}), rather than by a finite value of Eq.~(\ref{eq:NreCook}). For the 68\% selection at $N_*=50$, we find $B=6.32$--$6.77$. For $N_*=60$ the corresponding interval is $B=-3.46$--$-3.21$. There is no 68\% scalar-index overlap at $N_*=70$; in its 95\% interval we obtain $B=-13.47$--$-13.21$. None of these intervals is compatible with $B=0$. Hence a constant radiation-like reheating stage is not matched by the selected trajectories under the assumptions used here. This conclusion concerns the instantaneous matching condition and should not be confused with the statement that a radiation component cannot be produced at the end of a more complicated reheating process.

\section{Post-inflationary potential and vacuum consistency}

\subsection{The shifted minimum for positive integration constant}

The formal matching analysis assumes that, during reheating, the energy density of the dominant component can be described by a redshifting fluid with approximately constant $w_{\rm re}$. Before interpreting the inferred temperature as the onset of the standard hot-Big-Bang era, it is therefore necessary to inspect the post-inflationary Einstein-frame potential. This is especially important for the positive integration-constant branch used in the large-field inflationary analysis.

At the radiative reference point $\phi=\phi_0$, the CW potential vanishes and the conformal factor is unity:
\begin{equation}
 V_{\CW}(\phi_0)=0,\qquad F(\phi_0)=1.
\end{equation}
Equation~(\ref{eq:U}) then gives
\begin{equation}
 U_{\eff}(\phi_0)=-\lambdabar.
 \label{eq:Uphi0}
\end{equation}
For any strictly positive $\lambdabar$, the potential is negative at this point. In addition,
\begin{equation}
 U_{\eff,\phi}(\phi_0)=4\xi\phi_0\lambdabar,
 \label{eq:dUphi0}
\end{equation}
so $\phi_0$ is not a stationary point when $\lambdabar\neq0$. The minimum relevant to the post-inflationary descent is therefore shifted away from the zero of the original CW potential.

We numerically scan $U_{\eff}(\phi)$ over the positive-field descent interval $0\leq\phi\leq\phi_{\rm end}$, including a local refinement around each grid minimum. For all strictly positive-$\lambdabar$ points in the selected observational ranges, the lowest value found on this interval is negative. The location can lie at an interior minimum below $\phi_0$ or at the boundary $\phi=0$ of the positive-field domain. Thus, we refer to it below as the minimum on the post-inflationary descent interval; a claim about a global minimum on an extended field domain would require specifying the continuation of the CW potential beyond the chosen positive-field branch.

\begin{figure}[H]
 \centering
 \includegraphics[width=0.82\textwidth]{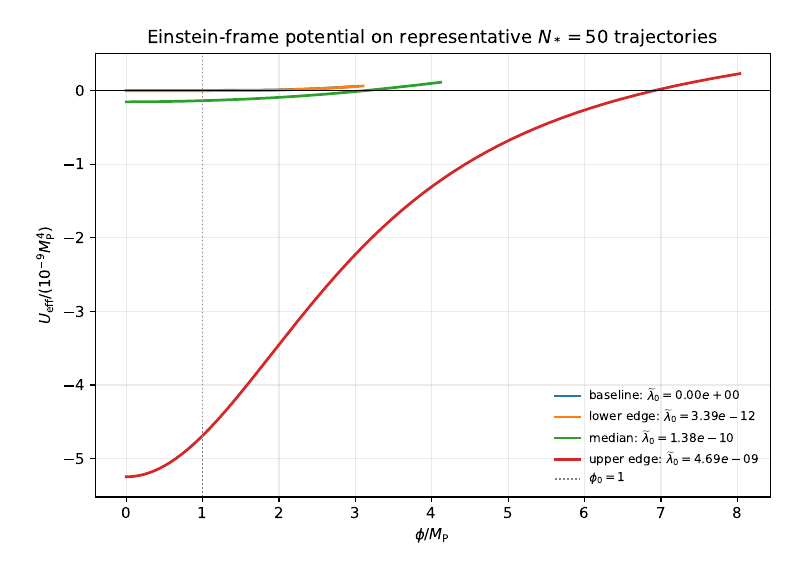}
 \caption{Einstein-frame potential profiles along the post-inflationary descent interval for representative $N_*=50$ solutions. The zero-$\lambdabar$ baseline is shown together with the lower-edge, median, and upper-edge points of the 68\% scalar-index selection. The vertical dotted line marks $\phi_0=1$.}
 \label{fig:potential}
\end{figure}

\begin{figure}[H]
 \centering
 \includegraphics[width=0.82\textwidth]{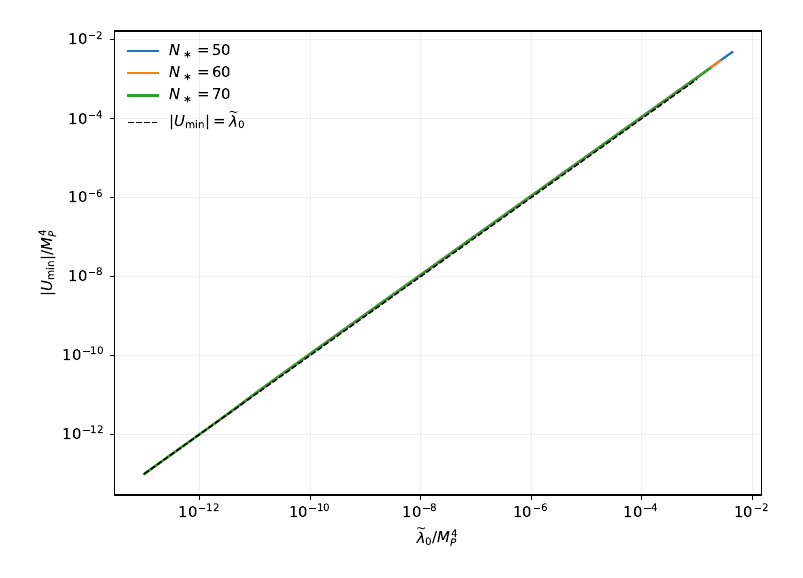}
 \caption{Magnitude of the lowest Einstein-frame potential value found on $0\leq\phi\leq\phi_{\rm end}$ as a function of the positive integration constant. The dashed line indicates $|U_{\min}|=\lambdabar$.}
 \label{fig:vacuum}
\end{figure}

Representative potential profiles for $N_*=50$ are shown in Fig.~\ref{fig:potential}. The zero-integration-constant baseline has its reference minimum at zero potential, whereas the positive-$\lambdabar$ curves lie below zero along the post-inflationary interval. Figure~\ref{fig:vacuum} shows the magnitude of the minimum as a function of $\lambdabar$. The numerical results are consistent with the analytic relation in Eq.~(\ref{eq:Uphi0}) and show that the negative vacuum contribution is not removed by the Einstein-frame field redefinition.


\begin{table}[H]
\centering
\caption{Vacuum diagnostics over the selected scalar-index intervals. $U_{\min}$ denotes the lowest potential value found on $0\leq\phi\leq\phi_{\rm end}$, not a claim about the global minimum on an unspecified extension of the field domain.}
\label{tab:vacuum}
\small
\begin{tabular}{ccccc}
\toprule
$N_*$ & confidence & $\phi_{\min}$ range & $U_{\min}/\MP^4$ range & $m_\chi$ range [GeV]\\
\midrule
50 & 68\% & $0$--$0.859$ & $-5.25\times10^{-9}$--$-3.44\times10^{-12}$ & $2.56\times10^{12}$--$8.26\times10^{13}$\\
50 & 95\% & $0$--$0.997$ & $-2.79\times10^{-8}$--$-1.00\times10^{-13}$ & $2.56\times10^{12}$--$1.90\times10^{14}$\\
60 & 68\% & $0$--$0.995$ & $-1.83\times10^{-10}$--$-1.00\times10^{-13}$ & $1.95\times10^{12}$--$1.41\times10^{13}$\\
60 & 95\% & $0$--$0.995$ & $-2.95\times10^{-9}$--$-1.00\times10^{-13}$ & $1.95\times10^{12}$--$5.68\times10^{13}$\\
70 & 95\% & $0$--$0.993$ & $-1.25\times10^{-10}$--$-1.00\times10^{-13}$ & $1.50\times10^{12}$--$1.08\times10^{13}$\\
\bottomrule
\end{tabular}
\end{table}

Here $m_\chi$ is the local canonical curvature scale,
\begin{equation}
 m_\chi^2=U_{\eff,\chi\chi}\big|_{\phi_{\min}}
 =\left.\frac{1}{K}\left(U_{\eff,\phi\phi}
 -\frac{K_{,\phi}}{2K}U_{\eff,\phi}\right)\right|_{\phi_{\min}},
 \label{eq:mchi}
\end{equation}
which is positive at the numerical minima retained in Table~\ref{tab:vacuum}. The local expansion is consequently quadratic to leading order about an interior stable minimum. If the inflaton undergoes rapid coherent oscillations about such a quadratic minimum, the averaged equation of state is $\langle w_\phi\rangle\simeq0$, consistent with the standard result for oscillations in a monomial potential [7]. This provides a model-motivated reason to highlight $w_{\rm re}=0$ as a benchmark, although it does not by itself establish the duration of reheating or the efficiency of energy transfer to radiation. Solutions whose minimum lies at the boundary $\phi=0$ are not assigned the quadratic-oscillation interpretation; the benchmark $w_{\rm re}=0$ is associated here with the interior quadratic minima.

\subsection{Why the formal reheating temperatures are conditional}

The negative minimum is not a small correction to the radiation density inferred from Eq.~(\ref{eq:Tre}). For the $N_*=50$ 68\% selection and $w_{\rm re}=0$, the ratio between the magnitude of the residual minimum and the formal radiation density at reheating is
\begin{equation}
 \frac{|U_{\min}|}{\rho_{\rm rad}(T_{\rm re})}
 \simeq 7.3\times10^{33}\text{--}2.5\times10^{34}.
 \label{eq:vacratio}
\end{equation}
A constant negative contribution does not redshift as $a^{-3(1+w_{\rm re})}$. It therefore cannot be included in the standard constant-$w_{\rm re}$ matching fluid and then ignored at the radiation-dominated epoch. Unless a physical mechanism in the theory cancels or otherwise resolves this contribution, the formal radiation bath obtained from Eq.~(\ref{eq:Tre}) would not dominate the total energy density in the usual way.

We do not remove the minimum by adding an arbitrary constant to the potential. In this model, a constant shift of the CW potential is degenerate with a shift of the unimodular integration constant in Eq.~(\ref{eq:U}); changing it only at the reheating stage would alter the theory being analyzed. A consistent resolution would have to be specified at the level of the action or by a well-defined additional sector, followed by a re-evaluation of the inflationary normalization and the reheating dynamics. The negative minimum is therefore a physical consistency issue that must accompany any interpretation of the numerical $N_{\rm re}$ and $T_{\rm re}$ values.

\section{Discussion and conclusions}

We have applied the standard constant-effective-equation-of-state reheating matching method to the large-field CW model in unimodular scalar--tensor gravity, using the Einstein-frame potential and kinetic factor derived in Ref.~[1]. The calculation follows the general strategy used in the unimodular Higgs reheating analysis of Ref.~[3], but replaces the Higgs/Jordan-frame inflationary sector with the canonical Einstein-frame CW dynamics. In particular, the scalar kinetic factor generated by the Weyl transformation is retained in the slow-roll parameters and e-fold integral, and the CW amplitude is re-normalized at every value of the unimodular integration constant.

The formal matching results show a clear dependence on the inflationary e-fold number. In the 68\% scalar-index selection, the $N_*=50$ large-field trajectory gives nonnegative reheating durations for the four representative values $w_{\rm re}=-1,-1/3,0,1/6$. The $w_{\rm re}=0$ benchmark yields $N_{\rm re}\simeq25.3$--$27.1$ and $T_{\rm re}\simeq4.7\times10^6$--$2.5\times10^7\,\mathrm{GeV}$, while the $w_{\rm re}=1/6$ branch fails the conservative BBN temperature test. For $N_*=60$, the same four equation-of-state values give negative formal durations, and for $N_*=70$ there is no 68\% scalar-index overlap. In the broader stiff-fluid extension, positive formal durations are obtained for $N_*=60$ with $w_{\rm re}=2/3,1$, and for $N_*=70$ at 95\% scalar-index confidence. The special radiation-like case $w_{\rm re}=1/3$ fails its matching consistency condition for the selected parameter sets.

The most important result of the present analysis is the accompanying vacuum-consistency diagnostic. On the positive integration-constant branch, $U_{\eff}(\phi_0)=-\lambdabar<0$, and $\phi_0$ is no longer stationary. A numerical scan over the post-inflationary descent interval confirms a negative minimum for every strictly positive integration-constant solution in the selected ranges. The negative contribution is many orders of magnitude larger than the formal radiation density in the $N_*=50$, $w_{\rm re}=0$ example. Thus the usual reheating matching equations provide conditional estimates, but they do not by themselves establish a self-consistent transition to a radiation-dominated hot Big-Bang universe for the positive-$\lambdabar$ branch.

The results above constitute the Einstein-frame constant-$w_{\rm re}$ reheating constraints for the large-field CW--UG solutions and the matching assumptions specified in Secs.~3 and 4. Their physical interpretation is fixed by the post-inflationary potential: on the positive-integration-constant branch, the negative residual contribution prevents the matched radiation density from being the sole component of the late-time energy budget unless that contribution is cancelled by a mechanism consistent with the underlying action. Thus, the tables and figures give the reheating parameters implied by the standard matching prescription, while the vacuum diagnostic specifies the condition required for those parameters to describe a conventional radiation-dominated history.

\section*{Declaration of competing interest}
The authors declare that they have no known competing financial interests or personal relationships that could have appeared to influence the work reported in this paper.

\section*{Funding declaration}
The authors declare that there was no funding.

\section*{Data availability}
The posterior samples used here come from public data releases hosted by the NASA LAMBDA archive, \url{https://lambda.gsfc.nasa.gov/product/}; see also the references. 

\clearpage

\appendix
\section{Potential derivatives and canonical curvature}

For completeness, the derivatives of the CW potential and conformal factor are
\begin{align}
 V_{\CW,\phi}&=4\gamma\phi^3\ln\left(\frac{\phi}{\phi_0}\right),\\
 V_{\CW,\phi\phi}&=4\gamma\phi^2\left[3\ln\left(\frac{\phi}{\phi_0}\right)+1\right],\\
 F_{,\phi}&=2\xi\phi,\qquad F_{,\phi\phi}=2\xi.
\end{align}
Writing $W(\phi)=V_{\CW}(\phi)-\lambdabar$, the first derivative of the Einstein-frame potential is
\begin{equation}
 U_{\eff,\phi}=\frac{V_{\CW,\phi}F-2F_{,\phi}W}{F^3}.
 \label{eq:Uprimeapp}
\end{equation}
Its second derivative can be expressed as
\begin{equation}
 U_{\eff,\phi\phi}=\frac{A_{,\phi}}{F^3}
 -\frac{3AF_{,\phi}}{F^4},
 \qquad A=V_{\CW,\phi}F-2F_{,\phi}W,
 \label{eq:Usecondapp}
\end{equation}
where
\begin{equation}
 A_{,\phi}=V_{\CW,\phi\phi}F-V_{\CW,\phi}F_{,\phi}
 -2F_{,\phi\phi}W.
\end{equation}
The canonical derivatives are
\begin{equation}
 U_{,\chi}=\frac{U_{,\phi}}{\sqrt K},\qquad
 U_{,\chi\chi}=\frac{1}{K}\left(U_{,\phi\phi}
 -\frac{K_{,\phi}}{2K}U_{,\phi}\right).
\end{equation}

\end{document}